\documentclass[journal]{IEEEtran}
\IEEEoverridecommandlockouts
\usepackage{cite}
\usepackage{amsmath,amssymb,amsfonts}
\usepackage{mathptmx}   
\usepackage{graphicx}
\usepackage{textcomp}
\usepackage{xcolor}
\usepackage{booktabs}
\usepackage{float}
\usepackage{microtype}
\usepackage{url}          
\usepackage{balance}
\usepackage{comment}
\def\BibTeX{{\rm B\kern-.05em{\sc i\kern-.025em b}\kern-.08em
    T\kern-.1667em\lower.7ex\hbox{E}\kern-.125emX}}

\begin{document}
\title{
Compile-Time Loading Calibration for Tall ReRAM Crossbars with 2-Bit Block-Scaled Weights
}
\author{Shaivi~Nandi and Madhav~Rao%
\thanks{S. Nandi and M. Rao are with the International Institute of Information Technology Bangalore (IIIT-B), Bengaluru, India (e-mail: shaivi.nandi@iiitb.ac.in; mr@iiitb.ac.in).}}
\markboth{IEEE Transactions on Computer-Aided Design of Integrated Circuits and Systems}%
{Nandi and Rao: Compile-Time Loading Calibration for Tall ReRAM Crossbars}
\maketitle

\begin{abstract}
Analog compute-in-memory (CIM) accelerators require aggressive weight quantization to fit neural networks on chip. The five signed levels of 2-bit block-floating-point FP2-E1M0, $\{0,\pm0.5,\pm1\}$, map directly onto a differential 2T2R Resistive RAM (ReRAM) pair using only three physical conductance states. Because each crossbar column yields one summed current, it carries a single shared scale factor, locking block size $B$ to tile height $M$. While amortising analog-to-digital converter (ADC) overheads favours tall tiles ($M\ge128$), larger $M$ exposes severe deterministic ohmic loading: across sense resistor $R_s$, bitline current is attenuated by $1/(1+R_sG_{\text{col}})$. Driving both cells of each weight on one bitline with opposite polarities lets a single ADC convert the signed sum, but at $M=128$ loading collapses raw CIFAR-10 ResNet-18 accuracy to 24.2\% across three seeds. Since $G_{\text{col}}$ is fixed after programming, a single compile-time 4-bit code per bitline cancels this attenuation digitally without calibration data or retraining. Paired with quantization-aware training at $B=M$, 4-bit activations, and a 6-bit ADC, a 128-row tile reaches $91.96\pm0.19\%$ accuracy---within 0.25 points of its digital ceiling---at 108.1\,TOPS/W tile efficiency ($2.8\times$ a calibrated 32-row tile). With distributed wire resistance and high-resistance cells, fitting the bitline constant to the compile-time resistive mesh keeps accuracy within 0.14 points of the lumped model up to $M=256$. Finally, updating constants from elapsed time and a nominal drift exponent maintains accuracy within 0.75 points of the ceiling for one year without array read-back.
\end{abstract}


\section{Introduction}
\IEEEPARstart{C}{onventional} deep neural network (DNN) accelerators are increasingly bottlenecked by the energy and latency of moving weights between off-chip memory and compute units. Analog compute-in-memory (CIM) using Resistive RAM (ReRAM) addresses this bottleneck by executing multiply-accumulate (MAC) operations directly inside the memory array. Because reprogramming ReRAM cells consumes orders of magnitude more energy than reading them, inference is strictly weight-stationary, making compact weight formats essential. In this work, we adopt the 2-bit block-floating-point format FP2-E1M0~\cite{fp2_CNN}, whose five signed levels ($\{-1,-0.5,0,+0.5,+1\}$) require only three conductance magnitudes in a differential 2T2R cell pair (Sec.~\ref{sec:fp2}), compared to 128 magnitudes for INT8. This representation requires two cells per weight.

Inside a ReRAM crossbar, Ohm's law ($I = V \cdot G$) and Kirchhoff's current law ($I_{\text{col}} = \sum V_i G_i$) define the operation representing dot products natively in the analog domain, though physical circuit non-idealities can severely degrade computational accuracy~\cite{shanbhag}. Block-scaled formats introduce an additional architectural coupling: FP2 shares a single scale factor across a block of $B$ weights~\cite{fp2_CNN}, and since a crossbar column produces one summed current, it can apply only one scale factor. Consequently, the block size is physically tied to the tile height ($B=M$). While the original FP2 specification fixes $B=32$, amortising ADC area and energy favours tall tiles ($M\ge128$). Setting $B=M$ therefore raises two central questions: whether analog readout remains accurate on tall columns, and whether FP2 preserves classification accuracy at large block sizes.

This paper makes three main contributions:
\begin{itemize}
    \item We show that under passive sense-resistor readout, the dominant error on tall columns is not zero-mean stochastic noise, but a deterministic loading gain $1/(1+R_sG_{\text{col}})$ whose attenuation intensifies with $M$ because $G_{\text{col}}$ scales linearly with $M$. We further quantify the residual error introduced by distributed wire resistance—both at the tile level and across the full network—and show that wire resistance ultimately dictates the practical upper bound on $M$ and the minimum required cell resistance (Sec.~\ref{sec:wire}).
    \item We present a data-free digital calibration scheme that stores one compile-time 4-bit code per bitline and applies it alongside the block scale after the ADC, using the sign-weighted readout of Liu \emph{et al.}~\cite{swtt}, which requires only one ADC per weight column. Our nodal solver agrees with \texttt{ngspice} within $5\times10^{-7}\,\%$ across 87,168 netlists at $M=32$ and 21,856 netlists at $M=128$ for split readout, and across 21,856 netlists at $M=128$ for the sign-weighted readout.
    \item Using three-seed quantization-aware training (QAT), we demonstrate that FP2 with 4-bit activations maintains accuracy for $B=M$ up to 256, and that 6-bit ADCs suffice across all evaluated heights, reaching 108.1\,TOPS/W at $M=128$ ($2.8\times$ a calibrated 32-row tile). We further show that conductance drift necessitates updating the calibration constants, that a read-free time-law update preserves accuracy over a one-year horizon, and we benchmark the approach against BatchNorm recalibration, transimpedance sensing, and write-verify programming.
\end{itemize}

\section{Background}
\subsection{2T2R ReRAM Cells}
\begin{figure}[!t]
    \centering
    \includegraphics[width=\columnwidth]{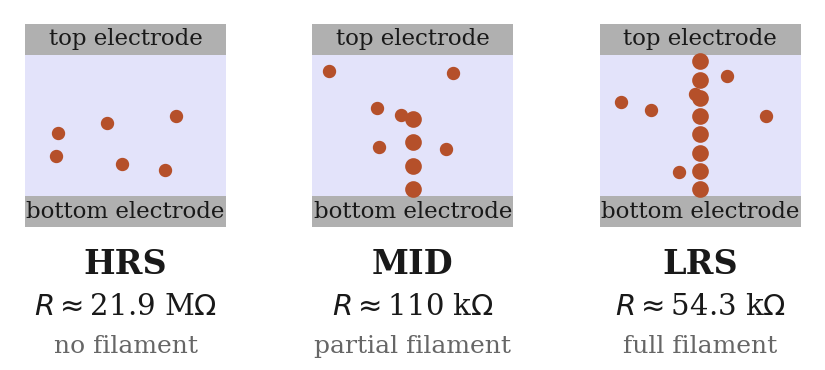}
    \caption{The three ReRAM resistance states used in this work at the operating point listed in Table~\ref{tab:params}.}
    \label{fig:reram_states}
\end{figure}

A ReRAM device consists of an insulating oxide film sandwiched between two metal electrodes. Applying a forward voltage forms a conductive filament across the oxide, placing the cell in a Low Resistance State (LRS), whereas reversing the bias ruptures the filament and returns the cell to a High Resistance State (HRS)~\cite{zahoor2020}, as illustrated in Fig.~\ref{fig:reram_states}. Encoding input activations as row voltages $V$ and weights as cell conductances $G=1/R$ realizes analog multiplication via Ohm's law ($I=V\cdot G$). Because physical conductances are strictly non-negative, signed weights are implemented using a differential 2T2R (two-transistor, two-resistor) pair, where each weight $w_i$ is represented by the difference between a positive cell $G^p_i$ and a negative cell $G^n_i$, such that $w_i \propto G^p_i - G^n_i$.

While filamentary cells can be programmed to intermediate conductance states, each additional level demands tighter programming tolerances and more write-verify iterations. We therefore restrict each cell to three states derived from the Stanford Verilog-A compact model of oxide RRAM~\cite{jiang2014}, scaled uniformly by $100\times$ at a fixed resistive contrast of 403: $R_{\text{LRS}}\approx54\,\text{k}\Omega$, $R_{\text{MID}}\approx110\,\text{k}\Omega$, and $R_{\text{HRS}}\approx21.9\,\text{M}\Omega$. The LRS conductance, $18.4\,\mu\text{S}$, lies within the 1--40\,$\mu$S range to which a fabricated RRAM compute-in-memory chip programs its weights~\cite{wan2022}. As shown in Sec.~\ref{sec:wire}, this high-resistance operating point is essential because $0.54\,\text{k}\Omega$ cells suffer over 30\% residual error from wire resistance even after calibration. While our baseline circuit model treats the access transistor as ideal, adding 1\,k$\Omega$ or 3\,k$\Omega$ in series with every cell (2--6\% of $R_{\text{LRS}}$) keeps calibrated accuracy within 0.40 percentage points of the digital ceiling of the same programmed levels at every $M$, compared to 0.23 percentage points without series resistance (Sec.~\ref{sec:headline}); because the transistor on-resistance is absorbed into the target cell resistance, it is automatically accounted for in the compile-time factor.

\subsection{The FP2-E1M0 Data Format}
\label{sec:fp2}
FP2-E1M0~\cite{fp2_CNN} represents each weight as $w_i=s\,\ell_i$, combining a five-level mantissa $\ell_i\in\{-1,-0.5,0,0.5,1\}$ with an 8-bit E8M0 scale factor $s$ shared across a block of $B$ weights. Encoding five discrete values requires more than two bits per weight; in digital memory, FP2 achieves an average of 2 bits per weight by packing two adjacent weights into a 4-bit word that shares a sign and exponent bit alongside a 2-bit zero flag~\cite{fp2_CNN}. Including the shared scale adds $8/B$ bits per weight, yielding 2.25 bits per weight at $B=32$.

In this work, we retain the FP2 level set and E8M0 block scale, but quantize each weight independently and set $B=M$. Without pair packing, five levels carry $\log_2 5\approx2.32$ bits of information (or 2.5 bits when two weights share a 5-bit code), though in a 2T2R crossbar every weight occupies two physical cells regardless. The packed 2.25-bit format is used only for the digital SRAM baseline in Sec.~\ref{sec:memory}. Because the two non-zero magnitudes are uniformly spaced, any symmetric five-level quantizer maps identically to the crossbar; we adopt FP2 specifically for its E8M0 scaling and established 2-bit accuracy.

As in the sign-weighted 2T2R array of Liu \emph{et al.}~\cite{swtt}, both cells of a 2T2R pair connect to the same bitline, with the positive cell driven by a wordline at $+V_i$ and the negative cell driven by a companion wordline at $-V_i$ (Sec.~\ref{sec:crossbar}). A weight level of $+1$ maps to $(G^p,G^n)=(G_{\text{LRS}},G_{\text{HRS}})$, $+0.5$ to $(G_{\text{MID}},G_{\text{HRS}})$, and $0$ to $(G_{\text{HRS}},G_{\text{HRS}})$, while negative levels swap the two cells. Every signed level thus maps onto one of three conductance magnitudes.

In practice, the programmed conductance ratios deviate slightly from ideal values: $R_{\text{MID}}/R_{\text{LRS}}\approx2.03$ rather than 2, and finite HRS conductance offsets every state, causing $+1$ to read as 0.998 and $+0.5$ as 0.491. Trimming $R_{\text{MID}}$ to roughly $108\,\text{k}\Omega$ eliminates this ratio error; alternatively, QAT can quantize directly to the measured levels. Note that a shared block scale cannot remove a mismatch in the ratio between levels.

\subsection{CNN Inference on Crossbar Arrays}
\label{sec:crossbar}
An $M\times K$ crossbar evaluates a vector-matrix multiplication in a single electrical settling period, accumulating cell currents along each bitline via Kirchhoff's current law. In our sign-weighted readout, each row uses two wordlines—one driving positive cells at $+V_i$ and the other driving negative cells at $-V_i$—with both cells of each weight sharing a single bitline. The ideal column current is therefore $I_{\text{total}} = \sum_{i=1}^M V_i (G^p_i - G^n_i)$, yielding the matrix-vector product $\mathbf{I} = (\mathbf{G}^p - \mathbf{G}^n)^\top \mathbf{V}$.

Measurements by Perez \emph{et al.} place the energy of a multilevel set operation on a single cell between 0.15 and 8\,nJ across programming schemes and target levels~\cite{perez2021}. Because reading a $54\,\text{k}\Omega$ cell at 0.1\,V for 12\,ns dissipates about 2\,fJ, writing costs $7.5\times10^{4}$ to $4\times10^{6}$ times more energy than reading. CNN inference therefore employs a weight-stationary dataflow in which weights remain programmed in the array throughout operation.

\section{Proposed Method}
\subsection{Physical Nodal Modeling of Ohmic Attenuation}
\label{sec:nodal}
In a ReRAM crossbar, input activations $x_i$ are converted into row voltages $V_i$ by digital-to-analog converters (DACs) and applied across cells of conductance $G_{ij}$. Ideally, the current entering the bottom of column $j$ follows Kirchhoff's current law: $I_{\text{ideal}, j} = \sum_{i=1}^{M} V_i \cdot G_{ij}$. To digitize this current passively, a sense resistor $R_s$ terminates the bitline, generating a sense voltage $V_{\text{sense}, j} = I_{\text{actual}, j} \cdot R_s$ for the ADC. Because $R_s > 0\,\Omega$, however, the bitline node rises above ground to $V_{\text{col}, j} = V_{\text{sense}, j}$, reducing the voltage across every cell in the column from $V_i$ to $(V_i - V_{\text{col}, j})$. Applying KCL at the column node gives:
$\frac{V_{\text{col}, j}}{R_s} = \sum_{i=1}^{M} (V_i - V_{\text{col}, j}) \cdot G_{ij}$.
Substituting $I_{\text{ideal}, j} = \sum_{i=1}^{M} V_i \cdot G_{ij}$ and defining the total column conductance as $G_{\text{col}, j} = \sum_{i=1}^{M} G_{ij}$ yields
$V_{\text{col}, j} (1 + R_s \cdot G_{\text{col}, j}) = R_s \cdot I_{\text{ideal}, j}$.
Replacing $V_{\text{col}, j} = I_{\text{actual}, j} \cdot R_s$ and cancelling $R_s$ produces the column loading relation as stated in Eq.~(\ref{eq:loading_gain}).
\begin{equation}
    I_{\text{actual}, j} = \frac{I_{\text{ideal}, j}}{1 + R_s \cdot G_{\text{col}, j}}.
    \label{eq:loading_gain}
\end{equation}
Under sign-weighted readout, where negative cells are driven at $-V_i$, the identical nodal analysis yields Eq.~(\ref{eq:loading_gain}) with $I_{\text{ideal},j}=\sum_i V_i(G^p_{ij}-G^n_{ij})$ and $G_{\text{col},j}=\sum_i(G^p_{ij}+G^n_{ij})$; both cells of every weight load the bitline node irrespective of weight polarity.

\begin{figure}[!t]
    \centering
    \includegraphics[width=\columnwidth]{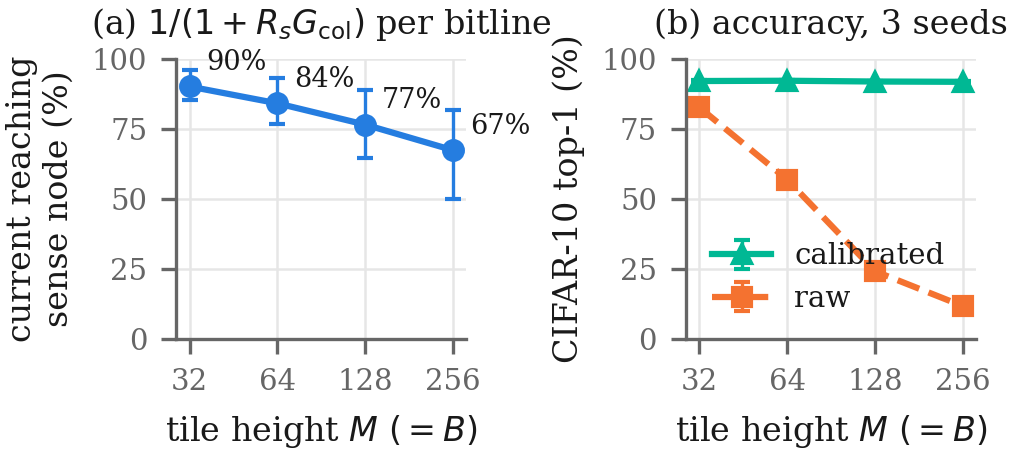}
    \caption{\textbf{Loading attenuation}: (a) Fraction of ideal current reaching the sense node, $1/(1+R_sG_{\text{col},j})$, across all bitlines of the deployed networks (mean with 5th--95th percentile bars), dropping from 90.2\% at $M=32$ to 67.4\% at $M=256$ (sign-weighted readout, $54\,\text{k}\Omega$ cells, $R_s=835\,\Omega$). (b) Raw and calibrated ResNet-18 accuracy on CIFAR-10 (mean $\pm$ std across three QAT seeds).}
    \label{fig:loading_attenuation}
\end{figure}

Equation~(\ref{eq:loading_gain}) shows that the bitline current suffers a systematic, conductance-dependent attenuation given by $\eta_j = 1/(1 + R_s \cdot G_{\text{col}, j})$. Because $G_{\text{col}, j}$ grows linearly with tile height $M$, scaling columns taller to amortise ADC cost depresses the retained current: on the deployed networks, 90\% of the ideal current reaches the sense node at $M=32$ and 67\% at $M=256$ (Fig.~\ref{fig:loading_attenuation}a). The loss per layer is moderate, but it repeats in each of the 19 analog layers, whose BatchNorm statistics were fixed in training, so raw accuracy collapses (Fig.~\ref{fig:loading_attenuation}b).

\subsection{Compile-Time Per-Bitline Calibration Theory}
\label{sec:calibration}
Many analog CIM simulators abstract device non-idealities as independent, zero-mean Gaussian perturbations on individual conductances—an assumption stated explicitly by Joshi \emph{et al.}~\cite{joshi2020} and adopted for bitcell variation and DAC mismatch by Roy \emph{et al.}~\cite{shanbhag}. Conversely, circuit-level frameworks such as RxNN~\cite{rxnn} explicitly model sense and interconnect resistances, while CxDNN~\cite{cxdnn} and the IBM Analog Hardware Acceleration Kit~\cite{aihwkit} introduce per-column compensation or output scaling. Unlike fitted or training-based schemes, our correction is closed-form and derived solely from the target conductances, requiring no calibration data, regression, or retraining.

A zero-mean, per-cell noise model fundamentally misrepresents ohmic loading for two reasons: loading introduces a systematic attenuation rather than zero-mean scatter, and it acts coherently across all cells on a bitline—growing with $M$ rather than averaging down as $1/\sqrt{M}$. Yet because weights are programmed once and remain static during inference, $G_{\text{col},j}$ is a compile-time constant that can be inverted digitally.

Since both cells of each 2T2R weight load the same bitline node (Sec.~\ref{sec:crossbar}), a single compile-time constant per bitline,
$\alpha_j=1+R_sG_{\text{col},j}=1+R_s\sum_{i=1}^{M}(G^p_{ij}+G^n_{ij})$,
cancels the attenuation when multiplied with the digitized ADC output as expressed in Eq.~(\ref{eqn:scale}).
\begin{equation}
    I_{\text{calibrated},j}=\alpha_j\,I_{\text{actual},j}=I_{\text{ideal},j}=(G^p_j-G^n_j)^\top V.
    \label{eqn:scale}
\end{equation}
By contrast, a split readout that routes positive and negative cells to separate bitlines requires two gain factors and twice as many ADCs per weight column; Sec.~\ref{sec:readout} evaluates this trade-off. Within the lumped model of Eq.~(\ref{eq:loading_gain}), Eq.~(\ref{eqn:scale}) is exact up to floating-point precision (residual error below $10^{-12}\%$). Sec.~\ref{sec:wire} quantifies the residual error once distributed wire resistance is introduced.

Because $B=M$, every column segment carries one block scale $s$, giving a digital output $s\,\alpha_j I_{\text{actual},j}$. The calibration factors depend solely on the programmed weights—never on activations or input data—so they are computed once at compile time and reused across all inferences. To minimize storage and datapath cost, we quantize $\alpha_j$ to a 4-bit affine code per layer: each factor is rounded to one of 16 uniformly spaced levels between the layer's minimum and maximum gains, $\hat\alpha_j=\alpha_{\min}+k_j\Delta$, where $\Delta=(\alpha_{\max}-\alpha_{\min})/15$ and $k_j\in\{0,\dots,15\}$. Each layer stores the per-bitline integer $k_j$ alongside the two shared scalars $\alpha_{\min}$ and $\Delta$, while the E8M0 block scale remains an 8-bit shift. Because $\alpha_{\min}$ and $\Delta$ are constant across the layer, they factor out of the tile accumulation: for each ADC output $y$, the datapath performs a 4-bit $\times$ 6-bit multiply $k_jy$, accumulates $\sum s\,y$ and $\sum s\,k_jy$ via shifts and adds, and applies $\alpha_{\min}$ and $\Delta$ once per final output. At $M=128$, ResNet-18 requires 87,424 factors—just 43.7\,kB of storage alongside $2.2\times10^7$ ReRAM cells. Relative to floating-point factors, 4-bit codes shift accuracy by at most 0.16 percentage points (and 8-bit codes by at most 0.15 points) at any $M$, well below our 0.3-point evaluation noise floor (Sec.~\ref{sec:eval}). Estimating the multiplier energy from the 0.2\,pJ of an 8-bit multiply at 45\,nm~\cite{horowitz}, scaled by operand-width product and doubled for 65\,nm, the correction multiply accounts for 6.6\% of tile energy at $M=128$ (Sec.~\ref{sec:adc}).

\subsection{Quantization-Aware Training (QAT) Co-Design}
While calibration eliminates ohmic loading distortion, coarse 2-bit block quantization still incurs rounding error as more weights share a single scale. We therefore fine-tune each network with quantization-aware training (QAT) matched to the target block size. During the forward pass, weights are quantized to the FP2-E1M0 grid with shared block scaling, and gradients propagate via a straight-through estimator so the network adapts to the reduced resolution.

\begin{figure}[!t]
    \centering
    \includegraphics[width=\columnwidth]{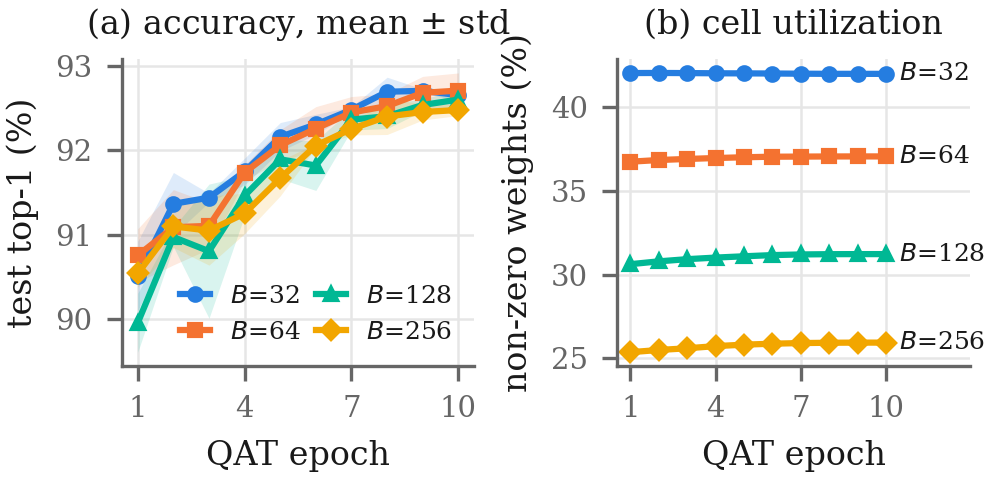}
    \caption{\textbf{QAT fine-tuning}: (a) ResNet-18 test accuracy on CIFAR-10 across 10 QAT epochs (mean $\pm$ std over three seeds per block size). (b) Fraction of non-zero weights, which remains nearly constant as accuracy improves, indicating that QAT adapts network parameters to the fixed quantization grid.}
    \label{fig:qat_history}
\end{figure}

Each model is trained from scratch in FP32 for 30 epochs and subsequently fine-tuned with FP2 weights for 10 epochs. Both stages use SGD (momentum 0.9, weight decay $5\times10^{-4}$, batch size 256), cosine learning-rate decay starting at 0.1 (FP32) and 0.01 (QAT), and standard CIFAR-10 augmentation (4-pixel padded random crops and horizontal flips). Each block's E8M0 scale is chosen as the smallest power of two not less than the maximum weight magnitude in the block. The stem convolution and final classifier remain in full precision. Across three random seeds per block size—retaining the final-epoch weights rather than selecting by test accuracy—the 12 FP32 baselines average $92.74\pm0.20\%$. After QAT, FP2 networks with full-precision activations reach $92.65\pm0.07\%$, $92.71\pm0.21\%$, $92.60\pm0.12\%$, and $92.48\pm0.07\%$ at $B=32$, 64, 128, and 256, staying within 0.26 percentage points of FP32 (Fig.~\ref{fig:qat_history}). Quantizing activations to 4 bits establishes digital ceilings of $92.35\pm0.06\%$, $92.40\pm0.15\%$, $92.21\pm0.06\%$, and $92.03\pm0.18\%$. The ablations in Secs.~\ref{sec:eval} and~\ref{sec:sota} use a single earlier checkpoint per $B$ whose epoch was chosen on the test set; its digital ceiling lies within 0.25 percentage points of the three-seed mean, and its calibrated accuracy within 0.40 points.

\subsection{SPICE Validation of the Solver}
Our vectorized GPU solver evaluates the nodal equations of Sec.~\ref{sec:nodal} and is verified directly against \texttt{ngspice}~\cite{ngspice}. For split readout with $0.54\,\text{k}\Omega$ cells, both solvers agree within $5\times10^{-7}\,\%$ across 87,168 netlists at $M=32$ and 21,856 netlists at $M=128$. For the sign-weighted readout with $54\,\text{k}\Omega$ cells and $R_s=835\,\Omega$, agreement is within $1.6\times10^{-7}\,\%$ across 21,856 netlists at $M=128$, and within $5\times10^{-7}\,\%$ across 21,856 netlists for each of the remaining readout and resistance combinations in Sec.~\ref{sec:readout}. Each tile has $M$ rows and 16 weight columns with two cells per weight ($2M\times16$ cells; 4,096 at $M=128$). Every tile across the 19 analog layers is driven with 32 activation vectors from CIFAR-10 images, simulated as four netlists of eight vectors, so the counts above correspond to netlists: $21{,}856=5{,}464$ tiles $\times\,4$ at $M=128$, and $87{,}168=21{,}792$ tiles $\times\,4$ at $M=32$. This verification confirms that our GPU solver matches the circuit equations accurately, though it does not replace silicon validation of the circuit model itself (Sec.~\ref{sec:limitations}). The simulator, hardware model, figures, and raw logs are publicly available~\cite{fp2_rram_cnn}.

\subsection{Distributed Wire Resistance}
\label{sec:wire}
The lumped model concentrates all series resistance in $R_s$, whereas a physical array also exhibits wordline-driver resistance and interconnect resistance per cell pitch along both wordlines and bitlines. Because a sign-weighted bitline connects $2M$ cells, a $0.5\,\Omega$/cell bitline resistance accumulates $128\,\Omega$ between the top cell and the sense node at $M=128$. Each cell consequently sees a distinct series path. Although the output current remains linear in the inputs, $I_j=\sum_i a_{ij}V_i$, with compile-time constants $a_{ij}$, the effective matrix $a_{ij}$ is no longer a scalar multiple of $G^p_{ij}-G^n_{ij}$ along each column, preventing a single bitline gain from achieving exact cancellation.

We solve the full 2D resistive mesh for each tile assuming $0.5\,\Omega$/cell on both wordlines and bitlines and a $50\,\Omega$ wordline driver (typical rather than PDK-specific values). Table~\ref{tab:wire} reports the mean output error remaining after closed-form calibration on a random FP2 tile ($K=16$, 32 input vectors at 50\% sparsity). With $54\,\text{k}\Omega$ cells and $R_s=835\,\Omega$, the mean residual is 0.86\% at $M=32$, 3.7\% at $M=128$, and 12.3\% at $M=256$, whereas $0.54\,\text{k}\Omega$ cells exceed 30\% error at every height. Wire resistance therefore dictates the minimum viable cell resistance for tall calibrated tiles, motivating our $54\,\text{k}\Omega$ operating point.

Because the mesh transfer coefficients $a_{ij}$ are determined solely by the layout and target weights, each bitline's scalar gain can alternatively be fitted to $a_{ij}$ via least squares at compile time instead of using $1+R_sG_{\text{col},j}$. This mesh-fitted calibration requires wire-resistance estimates but still uses no data, lowering the tile mean residual to 0.26\%, 2.1\%, and 11\% at $M=32$, 128, and 256. Table~\ref{tab:wire_net} evaluates full-network CIFAR-10 accuracy with wire resistance enabled in every tile. Using the closed-form gain, wire resistance incurs 0.31 percentage points of loss at $M=128$ and 1.85 points at $M=256$ relative to the lumped model; using the mesh-fitted gain, accuracy stays within 0.14 percentage points of the lumped model across all heights and within 0.30 points of the digital ceiling at $M=256$.

\begin{table}[!t]
    \centering
    \caption{Mean output error after closed-form per-bitline calibration with wire resistance, expressed as \% of mean output (uncalibrated readout in brackets). Sign-weighted readout, one random tile per point.}
    \label{tab:wire}
    \resizebox{\columnwidth}{!}{%
    \begin{tabular}{|c|c|c|c|c|}
        \hline
        $R_{\text{LRS}}$ & $R_s$ & $M=32$ & $M=128$ & $M=256$ \\
        \hline
        $0.54\,\text{k}\Omega$ & $20\,\Omega$  & 45.0 (67.8) & 68.2 (90.3) & 91.1 (95.4) \\ \hline
        $0.54\,\text{k}\Omega$ & $835\,\Omega$ & 32.7 (97.8) & 62.8 (99.4) & 133 (99.7) \\ \hline
        $5.4\,\text{k}\Omega$  & $20\,\Omega$  & 8.7 (14.8)  & 34.7 (48.4) & 63.4 (73.8) \\ \hline
        $5.4\,\text{k}\Omega$  & $835\,\Omega$ & 5.7 (76.6)  & 18.3 (92.8) & 63.6 (96.3) \\ \hline
        $54\,\text{k}\Omega$   & $20\,\Omega$  & 0.97 (1.7)  & 6.3 (8.8)   & 20.5 (24.3) \\ \hline
        $54\,\text{k}\Omega$   & $835\,\Omega$ & \textbf{0.86} (24.1) & \textbf{3.7} (55.7) & \textbf{12.3} (72.5) \\
        \hline
    \end{tabular}%
    }
\end{table}

\begin{table}[!t]
    \centering
    \caption{CIFAR-10 accuracy (\%) with wire resistance in every tile ($0.5\,\Omega$/cell, $50\,\Omega$ driver), sign-weighted readout, $54\,\text{k}\Omega$, $R_s=835\,\Omega$, 4-bit activations, 6-bit ADC, and 4-bit factor codes.}
    \label{tab:wire_net}
    \resizebox{\columnwidth}{!}{%
    \begin{tabular}{|c|c|c|c|c|c|}
        \hline
        $B{=}M$ & \textbf{Ceiling} & \textbf{Lumped} & \textbf{Wires, raw} & \textbf{Wires, closed-form} & \textbf{Wires, mesh-fitted} \\
        \hline
        32  & 92.10 & 92.07 & 80.73 & 91.99 & 92.15 \\ \hline
        64  & 92.36 & 92.24 & 57.73 & 92.17 & 92.10 \\ \hline
        128 & 92.40 & 92.36 & 12.29 & 92.05 & \textbf{92.37} \\ \hline
        256 & 92.12 & 91.90 & 10.00 & 90.05 & 91.82 \\
        \hline
    \end{tabular}%
    }
\end{table}

\section{Experimental Evaluation \& Co-Design Sweeps}
\label{sec:eval}
Unless noted otherwise, all experiments use the parameters in Table~\ref{tab:params}, the sign-weighted readout, and the full 10,000-image CIFAR-10 test set. Device resistances come from a calibrated Verilog-A compact model, while peripheral and memory metrics are drawn from published 65\,nm (or near-65\,nm) measurements. Activations are quantized to 4 bits and driven by 4-bit row DACs, with each layer's clipping threshold set to the 99.99th percentile of its inputs across 512 training images. Each tile's ADC full scale is fitted sequentially layer by layer on those same 512 images and then frozen, clipping any higher test inputs. Calibration factors use the 4-bit affine encoding (Sec.~\ref{sec:calibration}) unless specified otherwise. Ablation sweeps evaluate one network per $B$ (Sec.~III-C), whereas headline results report mean $\pm$ standard deviation across three QAT seeds. SRAM standby leakage is scaled from the 2.2\,\textmu W measured on a 256\,kb 65\,nm 8T macro at 350\,mV~\cite{verma2008} by $14\times$ to 120\,pW/bit, consistent with the ${\geq}10\times$ voltage scaling reported therein. All accuracy evaluations run on an NVIDIA RTX 4070 GPU, and differences below 0.3 percentage points are treated as within numerical noise.

\begin{table}[!t]
    \centering
    \caption{Simulation parameters.}
    \label{tab:params}
    \resizebox{\columnwidth}{!}{%
    \begin{tabular}{|l|l|l|}
        \hline
        \textbf{Parameter} & \textbf{Value} & \textbf{Source} \\
        \hline
        Technology node & 65\,nm & --- \\ \hline
        $R_{\text{LRS}}$, $R_{\text{MID}}$, $R_{\text{HRS}}$ & 54.3\,k$\Omega$, 110\,k$\Omega$, 21.9\,M$\Omega$ & \cite{jiang2014} $\times100$ \\ \hline
        Access transistor & ideal; 1 and 3\,k$\Omega$ series tested & Sec.~\ref{sec:headline} \\ \hline
        Readout & one bitline per weight, $\pm V$ wordlines & this work \\ \hline
        Wire resistance & 0.5\,$\Omega$/cell (WL, BL), 50\,$\Omega$ driver & typical; Sec.~\ref{sec:wire} \\ \hline
        $R_s$, $V_{\text{read}}$ & 835\,$\Omega$, 0.1\,V & \cite{shanbhag}; design choice \\ \hline
        Activations, DAC & 4\,bit, clip at 99.99th percentile per layer & design choice \\ \hline
        ADC resolution, energy & 6\,b, 20\,fJ/conv-step & \cite{firlej2024} \\ \hline
        ADC full scale & per tile, fitted on 512 training images & this work \\ \hline
        Correction factor & 4-bit code, affine per layer & this work \\ \hline
        Correction multiply & 0.2\,pJ (8\,b, 45\,nm), scaled & \cite{horowitz} \\ \hline
        1T1R cell area & 40\,$F^2$ & assumed; cf.\ 31\,$F^2$~\cite{shim2020} \\ \hline
        6T SRAM cell area & 140\,$F^2$ & assumed; cf.\ 150--200\,$F^2$~\cite{shim2020} \\ \hline
        SRAM retention leakage & 120\,pW/bit & derived from~\cite{verma2008} (8T) \\ \hline
        ReRAM write & 0.15--8\,nJ/cell & \cite{perez2021}, Fig.~10 \\ \hline
        Drift law $G_0(t/t_{\text{ref}})^{-\nu}$, $t_{\text{ref}}=1$\,s & --- & form from~\cite{pries2022} (PCM) \\ \hline
        \quad $\nu$ (LRS, HRS), spread $\sigma_\nu$ & 0.01, 0.05; 0.004 (0--0.008) & assumed; see \S\ref{sec:drift} \\ \hline
        Block size, shared scale & $B{=}M$ (32--256), E8M0 & this work; FP2 uses 32~\cite{fp2_CNN} \\
        \hline
    \end{tabular}%
    }
\end{table}

\subsection{Headline Comparison: Baseline vs. Proposed}
\label{sec:headline}
Table~\ref{tab:headline} compares four configurations of the sign-weighted readout on CIFAR-10 ResNet-18, all employing 4-bit activations, 6-bit ADCs, 4-bit factor codes, $54\,\text{k}\Omega$ cells, and $R_s=835\,\Omega$. At the standard FP2 block size ($B=M=32$), uncalibrated readout drops 9.6 percentage points over three QAT seeds, whereas calibration recovers $92.14\pm0.27\%$ at 38.1\,TOPS/W. Scaling tile height to $M=128$ boosts tile efficiency by $2.8\times$ to 108.1\,TOPS/W, but collapses raw accuracy to $24.2\pm2.3\%$; applying per-bitline calibration restores accuracy to $91.96\pm0.19\%$, within 0.25 percentage points of the digital ceiling. Calibration does not itself reduce energy—rather, it makes tall, energy-efficient tiles viable.

On the single ablation network at $M=128$, adding distributed wire resistance yields 92.05\% accuracy with the closed-form gain and 92.37\% with the mesh-fitted gain (Sec.~\ref{sec:wire}). Including 1\,k$\Omega$ or 3\,k$\Omega$ of access-transistor resistance in series with every cell keeps calibrated accuracy within 0.40 percentage points of the ceiling at all heights. Reported energies account for ADCs, bipolar wordline drivers, partial-sum accumulation, and the digital correction multiply, while excluding chip-level buffers and interconnect. ADC resolution scaling is examined separately in Sec.~\ref{sec:adc}.

\begin{table}[!t]
    \centering
    \caption{Headline comparison on CIFAR-10, ResNet-18. Sign-weighted readout, 4-bit activations, 6-bit ADC, 4-bit factor codes, $R_{\text{LRS}}=54\,\text{k}\Omega$, and $R_s=835\,\Omega$ (simulated, tile level).}
    \label{tab:headline}
    \resizebox{\columnwidth}{!}{%
    \begin{tabular}{|l|c|c|c|c|}
        \hline
        \textbf{Metric} & \textbf{Raw, short} & \textbf{Calibrated, short} & \textbf{Raw, tall} & \textbf{Proposed} \\
        \hline
        Tile height, block size ($M{=}B$) & 32 & 32 & 128 & \textbf{128} \\ \hline
        Per-bitline calibration & No & Yes & No & \textbf{Yes} \\ \hline
        Top-1 accuracy, 3 seeds & 82.73 $\pm$ 1.08\% & 92.14 $\pm$ 0.27\% & 24.23 $\pm$ 2.33\% & \textbf{91.96 $\pm$ 0.19\%} \\ \hline
        Digital FP2 ceiling, 3 seeds & 92.35 $\pm$ 0.06\% & 92.35 $\pm$ 0.06\% & 92.21 $\pm$ 0.06\% & 92.21 $\pm$ 0.06\% \\ \hline
        Top-1, one network, lumped & 81.62\% & 92.07\% & 14.05\% & \textbf{92.36\%} \\ \hline
        Top-1, one network, with wires$^{\mathrm{a}}$ & 80.73\% & 91.99 / 92.15\% & 12.29\% & \textbf{92.05 / 92.37\%} \\ \hline
        Energy per MAC$^{\mathrm{b}}$ & 0.0525\,pJ & 0.0525\,pJ & 0.0185\,pJ & \textbf{0.0185\,pJ} \\ \hline
        Energy efficiency$^{\mathrm{b}}$ & 38.1\,TOPS/W & 38.1\,TOPS/W & 108.1\,TOPS/W & \textbf{108.1\,TOPS/W} \\ \hline
        Energy per image$^{\mathrm{b}}$ & 29.1\,\textmu J & 29.1\,\textmu J & 10.2\,\textmu J & \textbf{10.2\,\textmu J} \\ \hline
        Latency per image & 1.58\,ms & 1.58\,ms & 0.43\,ms & \textbf{0.43\,ms} \\
        \hline
        \multicolumn{5}{|l|}{\footnotesize $^{\mathrm{a}}$\,Closed-form / mesh-fitted per-bitline constant (Sec.~\ref{sec:wire}).} \\
        \multicolumn{5}{|l|}{\footnotesize $^{\mathrm{b}}$\,Includes the correction multiply (8.9\% at $M{=}32$, 6.6\% at $M{=}128$), which the raw columns do not need.} \\ \hline
    \end{tabular}%
    }
\end{table}

\subsection{Sense Resistance}
\label{sec:rsense}
Roy \emph{et al.} showed that compute signal-to-noise ratio (SNR) balances ADC clipping against quantization noise at an optimal sense resistance of $R_s^*=835\,\Omega$ for their ReRAM parameters~\cite{shanbhag}, which we adopt as our design point. Increasing $R_s$ boosts the voltage swing at the ADC input at the expense of stronger ohmic loading: at $M=128$, uncalibrated accuracy drops to 14.05\%, whereas calibration recovers 92.36\%. As established in Sec.~\ref{sec:wire}, the required cell resistance is constrained by wire resistance rather than by the calibration scheme.

\subsection{Robustness to Device Variability}
\label{sec:robustness}
Physical programming introduces cell-to-cell conductance scatter, which we model by multiplying each programmed conductance by an independent log-normal factor $\exp(\sigma_{dev}z)$, $z\sim\mathcal{N}(0,1)$, for $\sigma_{dev}\in[5\%, 20\%]$. Factors are sampled once per random seed and held constant across inference so that each seed models a distinct programmed chip (resampling per read would represent read noise and artificially average out). On each chip, we evaluate two calibration modes using 6-bit ADCs (fitted on the programmed chip), 8-bit factor codes, and five chips per point: \emph{Blind} calibration derives $\alpha_j$ at compile time from nominal target conductances (Sec.~\ref{sec:calibration}), whereas \emph{Measured-$\alpha$} reads back the programmed conductances once to compute $\alpha_j$.

\begin{figure}[!t]
    \centering
    \includegraphics[width=\columnwidth]{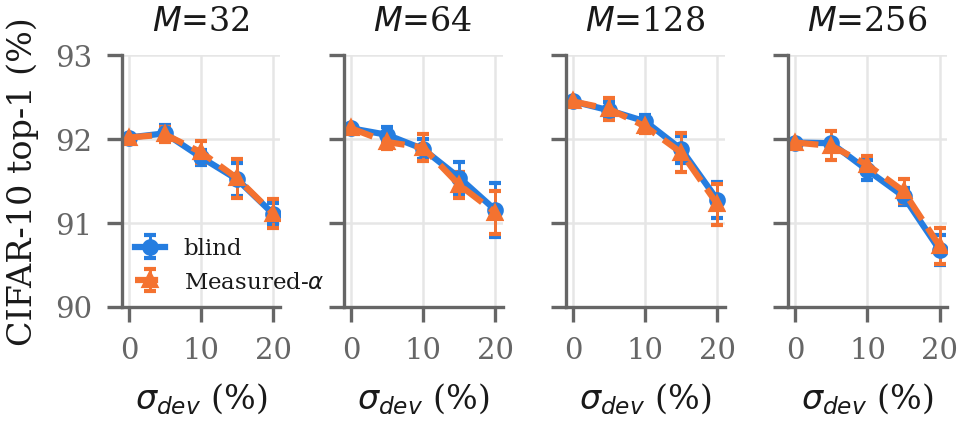}
    \caption{\textbf{Robustness to device variability}: CIFAR-10 accuracy versus log-normal programming scatter $\sigma_{dev}$ across tile heights for blind compile-time calibration and Measured-$\alpha$ (mean $\pm$ std over five programmed chips; one network per $M$, 8-bit factor codes).}
    \label{fig:variability_robustness}
\end{figure}

As summarized in Table~\ref{tab:variability} and Fig.~\ref{fig:variability_robustness}, blind calibration stays within 0.11 percentage points of the $\sigma_{dev}=0$ baseline at 5\% variation, within 0.33 points at 10\%, and within 1.28 points at 20\%. Measuring $\alpha_j$ after programming differs from blind calibration by at most 0.09 percentage points across all $M$ and $\sigma_{dev}$—well inside the 0.03 to 0.32 point chip-to-chip standard deviation. Sec.~\ref{sec:writeverify} explains why column-sum averaging makes per-chip $\alpha_j$ characterization unnecessary.

\begin{table}[!t]
    \centering
    \caption{CIFAR-10 accuracy (\%) against device variability $\sigma_{dev}$, sign-weighted readout, 4-bit activations, 6-bit ADC, and 8-bit factor codes (mean $\pm$ std over five programmed chips). Blind: compile-time $\alpha$. Measured-$\alpha$: $\alpha$ computed from read-back conductances.}
    \label{tab:variability}
    \resizebox{\columnwidth}{!}{%
    \begin{tabular}{|c|c|c|c|c|c|}
        \hline
        \textbf{$M$} & $\mathbf{\sigma_{dev}=0}$ & \textbf{5\%, blind} & \textbf{10\%, blind} & \textbf{20\%, blind} & \textbf{20\%, Measured-$\alpha$} \\
        \hline
        32  & 92.02 & 92.07 $\pm$ 0.10 & 91.78 $\pm$ 0.09 & 91.11 $\pm$ 0.12 & 91.11 $\pm$ 0.17 \\ \hline
        64  & 92.13 & 92.05 $\pm$ 0.09 & 91.88 $\pm$ 0.12 & 91.15 $\pm$ 0.32 & 91.12 $\pm$ 0.26 \\ \hline
        128 & 92.45 & 92.34 $\pm$ 0.10 & 92.21 $\pm$ 0.08 & 91.27 $\pm$ 0.22 & 91.22 $\pm$ 0.25 \\ \hline
        256 & 91.96 & 91.95 $\pm$ 0.03 & 91.63 $\pm$ 0.12 & 90.68 $\pm$ 0.18 & 90.72 $\pm$ 0.22 \\
        \hline
    \end{tabular}%
    }
\end{table}

\subsection{Conductance Drift}
\label{sec:drift}
Over time, structural relaxation of conductive filaments causes conductance to decay. We model this decay via the power law $G(t)=G_0(t/t_{\text{ref}})^{-\nu}$, originally fitted to amorphous phase-change memory~\cite{pries2022,joshi2020}. Here $G_0$ denotes the conductance left by programming at reference time $t_{\text{ref}}$; we set $t_{\text{ref}}=1$\,s after the final verify read and hold the conductance constant prior to $t_{\text{ref}}$. Because comparable ReRAM drift exponents are unavailable, we assume $\nu_{\text{LRS}}=0.01$ and $\nu_{\text{HRS}}=0.05$ with per-cell Gaussian dispersion $\sigma_\nu=0.004$; $\nu_{\text{LRS}}$ lies below and $\nu_{\text{HRS}}$ at the low end of the 0.042--0.101 range of~\cite{pries2022}, representing an optimistic drift regime. Drift is applied to arrays programmed with $\sigma_{dev}=10\%$, reporting the mean over three chips at $M=128$ with ADC references fixed at deployment.

We evaluate three maintenance policies. Under \emph{Once}, deployment factors $\alpha_j$ are never modified. Under \emph{Read-back refresh}, the array is read back periodically to recompute $\alpha_j$ from the drifted conductances, apply a per-bitline gain $g_j=\langle D_j^0,D_j^0\rangle/\langle D_j^0,D_j(t)\rangle$ (where $D_j=G^p_j-G^n_j$ and $D_j^0$ is its target) to restore weight magnitude, and re-range the ADC references. Read-back refresh serves as a per-bitline extension of the global drift compensation proposed by Joshi \emph{et al.}~\cite{joshi2020}, which periodically measures reference columns to rescale each layer with a single factor. Under \emph{Time-law update}, no array read-back occurs. Assuming uniform drift $G_{ij}(t)=G_{ij,0}(t/t_{\text{ref}})^{-\bar\nu}$ across column $j$, Eq.~(\ref{eq:loading_gain}) becomes
\begin{equation}
    I_j(t)=\frac{(t/t_{\text{ref}})^{-\bar\nu}\,I_{\text{ideal},j}}{1+R_sG_{\text{col},j,0}\,(t/t_{\text{ref}})^{-\bar\nu}},
    \label{eq:timelaw}
\end{equation}
so that $\alpha_j(t)=(t/t_{\text{ref}})^{\bar\nu}+R_sG_{\text{col},j,0}=\alpha_{j,0}-1+(t/t_{\text{ref}})^{\bar\nu}$ exactly restores $I_{\text{ideal},j}$, simultaneously compensating for both loading and weight decay. The hardware retains the original $\alpha_{j,0}$ codes and adds a single elapsed-time scalar $(t/t_{\text{ref}})^{\bar\nu}-1$ per layer—which in the affine encoding of Sec.~\ref{sec:calibration} updates only $\alpha_{\min}$—while keeping ADC references fixed at deployment. Here $\bar\nu$ is the compile-time conductance-weighted mean of the nominal per-state exponents across the layer's target conductances. This update relies on knowing the elapsed time since programming anchored to the same $t_{\text{ref}}$ as the drift law: a factor-$k$ mismatch in $t_{\text{ref}}$ leaves a uniform gain error of $k^{\bar\nu}$—roughly 4\% for $k=60$ and $\bar\nu=0.01$, matching the error incurred by the \emph{Once} policy after one minute.

Table~\ref{tab:drift} summarizes the accuracy trajectory. A static one-time calibration drops 1.1 percentage points within one minute, 7.5 points after one day, and 22.2 points after one year. Read-back refresh holds accuracy within 0.44 points of the 92.40\% ceiling throughout the entire year. Without touching the array, the time-law update tracks read-back refresh within 0.22 points up to one day, trails by 0.22 points at one month and 0.39 points at one year, and remains within 0.75 points of the digital ceiling after a full year.

Exponent dispersion $\sigma_\nu$ governs the long-term floor for both update methods: increasing $\sigma_\nu$ from 0 to 0.008 lowers one-year accuracy by roughly 0.9 points under either policy because a single per-bitline scalar cannot track independent per-cell drift. Meanwhile, the time-law penalty relative to read-back (0.33--0.39 points at one year) is insensitive to $\sigma_\nu$, stemming instead from approximating distinct LRS and HRS exponents with one $\bar\nu$, leaving ADC ranges fixed at deployment, and relying on nominal rather than programmed column sums. Because drift is temperature-dependent and temperature is not modeled here, operation under varying thermal conditions would require a temperature-aware $\bar\nu$ or occasional read-back.

\begin{table}[!t]
    \centering
    \caption{Conductance drift at $M=128$: CIFAR-10 accuracy (\%) across three calibration maintenance policies, mean $\pm$ std over three programmed chips ($\sigma_{dev}=10\%$), $\nu_{\text{LRS}}=0.01$, $\nu_{\text{HRS}}=0.05$, 4-bit activations and factor codes. Digital ceiling: 92.40\%.}
    \label{tab:drift}
    \resizebox{\columnwidth}{!}{%
    \begin{tabular}{|r|c|c|c|c|}
        \hline
        $t$ & $\sigma_\nu$ & \textbf{Once} & \textbf{Read-back refresh} & \textbf{Time-law update} \\
        \hline
        1\,min   & 0.004 & 91.28 $\pm$ 0.21 & 92.21 $\pm$ 0.02 & 92.26 $\pm$ 0.09 \\ \hline
        10\,min  & 0.004 & 90.20 $\pm$ 0.26 & 92.03 $\pm$ 0.11 & 92.17 $\pm$ 0.10 \\ \hline
        1\,h     & 0.004 & 88.89 $\pm$ 0.25 & 91.99 $\pm$ 0.08 & 92.21 $\pm$ 0.12 \\ \hline
        6\,h     & 0.004 & 87.04 $\pm$ 0.54 & 92.08 $\pm$ 0.14 & 92.06 $\pm$ 0.14 \\ \hline
        1\,day   & 0.004 & 84.89 $\pm$ 0.73 & 92.01 $\pm$ 0.16 & 92.03 $\pm$ 0.20 \\ \hline
        1\,month & 0.004 & 77.78 $\pm$ 1.35 & 91.96 $\pm$ 0.11 & 91.74 $\pm$ 0.22 \\ \hline
        1\,year  & 0.004 & 70.15 $\pm$ 1.79 & 92.04 $\pm$ 0.19 & 91.65 $\pm$ 0.26 \\
        \hline
        1\,year  & 0     & 70.47 $\pm$ 0.99 & 92.23 $\pm$ 0.26 & 91.90 $\pm$ 0.15 \\ \hline
        1\,year  & 0.008 & 71.40 $\pm$ 2.51 & 91.37 $\pm$ 0.31 & 90.99 $\pm$ 0.40 \\
        \hline
    \end{tabular}%
    }
\end{table}

\subsection{ADC Resolution Exploration}
\label{sec:adc}
Table~\ref{tab:adc_share} details tile energy and area breakdowns across column heights. Because each column incurs a fixed ADC conversion cost independent of $M$ while useful MAC work and driver energy scale with $M$, taller tiles steadily amortise converter overhead. Up to $M=128$, ADCs remain the single largest energy consumer; growing $M$ from 32 to 128 reduces the ADC energy share from 76.1\% to 56.1\% and lowers energy per MAC by $2.8\times$. Under bipolar drive—conservatively costed as two full DACs per row—wordline drivers claim an increasing budget, reaching 46\% of tile area (versus 38\% for ADCs) at $M=128$ and surpassing ADC energy at $M=256$ (51.9\% versus 41.5\%). Meanwhile, the 4-bit calibration multiply accounts for 8.9\% of tile energy at $M=32$ and drops to 4.9\% at $M=256$. Since SAR ADC energy scales as $2^N$, right-sizing bit resolution offers an orthogonal efficiency lever; we therefore sweep ADC precision from 4 to 8 bits at every height.

\begin{table}[!t]
    \centering
    \caption{Tile energy and area breakdowns versus tile height (sign-weighted readout, 6-bit ADC, 4-bit factor codes). Energy shares are weighted by per-image energy across the 19 analog convolutional layers.}
    \label{tab:adc_share}
    \resizebox{\columnwidth}{!}{%
    \begin{tabular}{|c|r|r|r|r|r|r|}
        \hline
        $B{=}M$ & \textbf{ADC energy} & \textbf{Multiply energy} & \textbf{ADC area} & \textbf{Driver area} & \textbf{pJ/MAC} & \textbf{TOPS/W} \\
        \hline
        32  & 76.1\% & 8.9\% & 60.6\% & 18.6\% & 0.0525 & 38.1 \\ \hline
        64  & 68.0\% & 8.0\% & 50.4\% & 31.0\% & 0.0294 & 68.0 \\ \hline
        128 & \textbf{56.1\%} & \textbf{6.6\%} & \textbf{37.8\%} & \textbf{46.4\%} & \textbf{0.0185} & \textbf{108.1} \\ \hline
        256 & 41.5\% & 4.9\% & 25.2\% & 61.9\% & 0.0138 & 145.2 \\
        \hline
        \multicolumn{7}{|l|}{\footnotesize Array power taken from the $M{=}128$ ngspice sweep; below 0.1\% of tile energy at every $M$.} \\ \hline
    \end{tabular}%
    }
\end{table}

\begin{table}[!t]
    \centering
    \caption{CIFAR-10 accuracy (\%) after calibration versus ADC resolution. Sign-weighted readout, 4-bit activations, and 8-bit factor codes; ADC full scale fixed per tile from 512 training images.}
    \label{tab:adc_sweep}
    \resizebox{\columnwidth}{!}{%
    \begin{tabular}{|c|c|c|c|c|c|}
        \hline
        \textbf{$M$} & \textbf{4-bit} & \textbf{5-bit} & \textbf{6-bit} & \textbf{8-bit} & \textbf{No ADC} \\
        \hline
        32  & 84.93 & 91.64 & \textbf{92.02} & 92.13 & 92.11 \\ \hline
        64  & 84.97 & 91.54 & \textbf{92.13} & 92.27 & 92.27 \\ \hline
        128 & 85.66 & 91.77 & \textbf{92.45} & 92.49 & 92.55 \\ \hline
        256 & 86.87 & 91.36 & \textbf{91.96} & 92.26 & 92.25 \\
        \hline
    \end{tabular}%
    }
\end{table}

\begin{figure}[!t]
    \centering
    \includegraphics[width=\columnwidth]{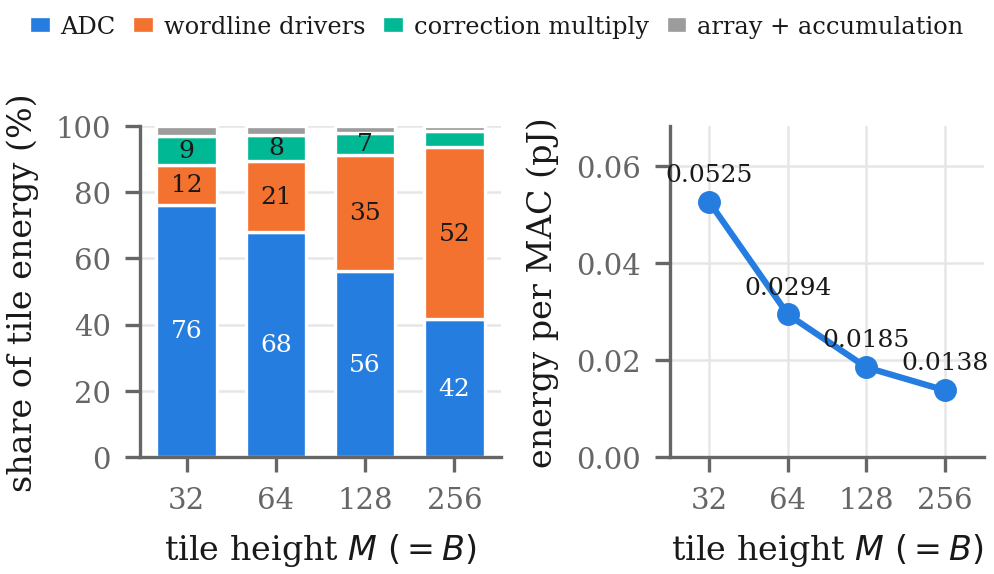}
    \caption{\textbf{Tile-level energy breakdown} versus tile height $M$ (sign-weighted readout, 6-bit ADC, 4-bit factor codes): share of tile energy consumed by the ADCs, wordline drivers, correction multiply, and remaining blocks (left), and energy per MAC (right).}
    \label{fig:energy_breakdown}
\end{figure}

As shown in Table~\ref{tab:adc_sweep}, 6-bit conversion remains within 0.30 percentage points of 8-bit conversion across all tile heights. Reducing resolution to 5 bits incurs 0.38 to 0.68 points of degradation, and 4 bits loses 5.1 to 7.2 points, establishing 6 bits as the minimum sufficient resolution up to $M=256$ while cutting SAR conversion energy by $4\times$ relative to 8 bits. Using a conversion energy of 20\,fJ/step—consistent with measured 65\,nm SAR ADCs at 50--90\,MS/s~\cite{firlej2024}—Fig.~\ref{fig:energy_breakdown} breaks down the per-MAC energy budget across array, DAC, and ADC components, illustrating the ADC share falling from 76.1\% at $M=32$ to 41.5\% at $M=256$ as wordline drivers grow.

\subsection{Readout Scheme}
\label{sec:readout}
In a split readout, the positive and negative cells of each weight occupy separate bitlines, requiring two ADCs per column and separate per-branch gain scaling prior to digital subtraction. The sign-weighted readout connects both cells to one bitline driven by $+V$ and $-V$, allowing a single ADC to digitize the signed sum and a single gain factor to correct it. Table~\ref{tab:readout} compares both schemes across the low- and high-resistance operating points using one ADC full scale per tile.

Without calibration, single-ADC readout degrades more sharply because both cells of every pair load the same bitline node: at $M=128$ and $54\,\text{k}\Omega$, raw accuracy falls to 14.05\% versus 73.73\% for split readout. After calibration, however, single-ADC readout stays within 0.28 percentage points of the digital ceiling at every height and operating point, whereas split readout loses up to 0.44 points at $0.54\,\text{k}\Omega$ and 0.66 points at $54\,\text{k}\Omega$ ($M=256$). This gap is consistent with quantization mechanics: split readout quantizes each branch independently before subtraction—accumulating two rounding errors—while single-ADC readout quantizes the signed sum once. At $M=128$ and $54\,\text{k}\Omega$, single-ADC readout achieves 108.1\,TOPS/W against 74.5\,TOPS/W for split readout ($1.45\times$) and reduces tile area by 13\%, as halving the ADC count outweighs the added wordline drivers.

\begin{table}[!t]
    \centering
    \caption{Post-calibration accuracy delta (calibrated minus digital FP2, percentage points), raw accuracy, and efficiency at $M=128$ by readout scheme (ResNet-18, CIFAR-10, 4-bit activations, 6-bit ADC, $B=M$). Accuracy uses 8-bit factor codes; efficiency uses 4-bit codes. Low $R$: $R_{\text{LRS}}=0.54\,\text{k}\Omega$, $R_s=20\,\Omega$. High $R$: $R_{\text{LRS}}=54\,\text{k}\Omega$, $R_s=835\,\Omega$.}
    \label{tab:readout}
    \setlength{\tabcolsep}{3pt}
    \resizebox{\columnwidth}{!}{%
    \begin{tabular}{|l|l|r|r|r|r|r|r|}
        \hline
        \textbf{Point} & \textbf{Readout} & \textbf{32} & \textbf{64} & \textbf{128} & \textbf{256} & \textbf{Raw@128} & \textbf{TOPS/W} \\ \hline
        Low $R$  & split  & $-0.21$ & $-0.05$ & $-0.18$ & $-0.44$ & 11.13 & 71.5 \\
                 & single & $0.00$ & $-0.28$ & $-0.09$ & $-0.17$ & 10.00 & 101.5 \\ \hline
        High $R$ & split  & $-0.28$ & $-0.39$ & $-0.56$ & $-0.66$ & 73.73 & 74.5 \\
                 & \textbf{single} & $\mathbf{-0.08}$ & $\mathbf{-0.23}$ & $\mathbf{+0.05}$ & $\mathbf{-0.16}$ & \textbf{14.05} & \textbf{108.1} \\ \hline
    \end{tabular}%
    }
\end{table}

\subsection{Memory Footprint and Density Benchmarks}
\label{sec:memory}
We benchmark our FP2-ReRAM weight storage against static RAM (SRAM) for an 11.16\,M-weight model. Because each 6T SRAM bit requires six transistors and draws continuous standby current, its array footprint and leakage are substantial (Table~\ref{tab:memory_bench}).

\begin{table}[!t]
    \centering
    \caption{Weight-array area and standby leakage for 11.16\,M weights at 65\,nm (memory cells only; converters, drivers, and buffers excluded).}
    \label{tab:memory_bench}
    \resizebox{\columnwidth}{!}{%
    \begin{tabular}{|l|c|c|c|}
        \hline
        \textbf{Storage} & \textbf{Bits/weight} & \textbf{Array area} & \textbf{Standby leakage} \\
        \hline
        SRAM, FP32 & 32 & 211.2\,mm$^2$ & 42.9\,mW \\ \hline
        SRAM, FP2 (packed, $B{=}32$) & 2.25 & 14.85\,mm$^2$ & 3.01\,mW \\ \hline
        \textbf{ReRAM 2T2R, FP2 levels} & \textbf{2 cells + 0.09 bit} & \textbf{4.39\,mm$^2$} & \textbf{0.13\,mW}$^{\mathrm{a}}$ \\
        \hline
        \multicolumn{4}{|l|}{\footnotesize $^{\mathrm{a}}$\,SRAM storing the 8-bit block scales and 4-bit correction codes, one each per 128 weights.} \\ \hline
    \end{tabular}%
    }
\end{table}

\begin{figure}[!t]
    \centering
    \includegraphics[width=\columnwidth]{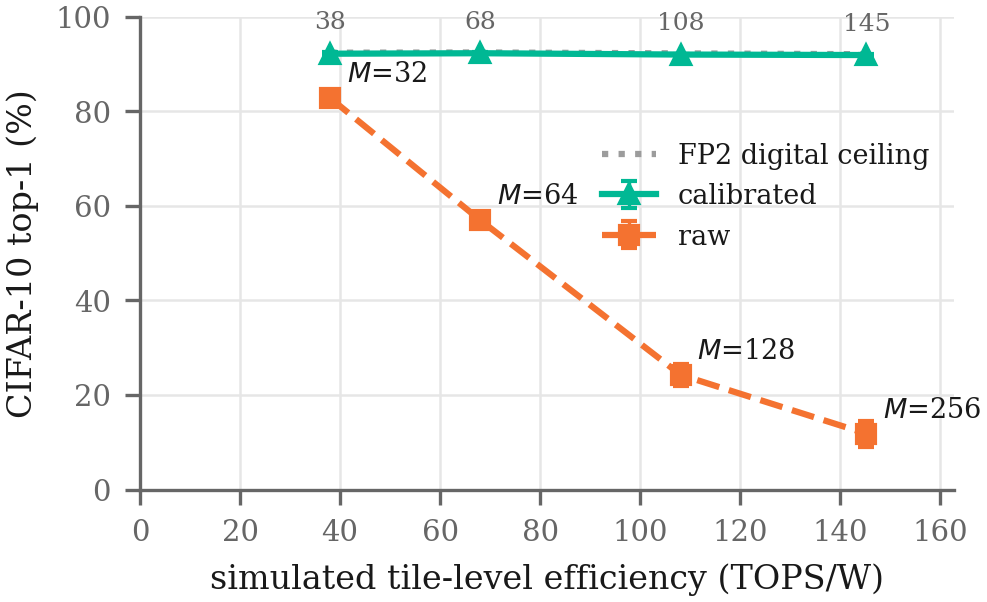}
    \caption{\textbf{Accuracy versus energy efficiency}: CIFAR-10 top-1 accuracy (\%) plotted against simulated tile-level efficiency (TOPS/W) for raw and calibrated readout from $M=32$ to 256 (mean $\pm$ std over three QAT seeds, with TOPS/W labeled above calibrated points). The dotted curve denotes the digital FP2 accuracy ceiling at each $M$, not a digital-SRAM baseline.}
    \label{fig:pareto}
\end{figure}

At the memory-array level, FP2-ReRAM achieves $3.38\times$ higher density than packed FP2 SRAM and $48.1\times$ higher density than FP32 SRAM, retaining weights with zero cell leakage aside from the small SRAM holding block scales and correction codes. These figures assume conservative cell footprints of 40\,$F^2$ per 1T1R cell and 140\,$F^2$ per 6T SRAM cell; substituting the 31\,$F^2$ and 150--200\,$F^2$ values measured in~\cite{shim2020} widens the density ratios to 4.4--$5.6\times$ and 63--$79\times$. However, these figures reflect memory cells alone: once ADCs (38\% of tile area), wordline drivers (46\%), and accumulation logic are included, the complete weight-stationary $M=128$ network spans 144.6\,mm$^2$, so the raw cell-density advantage does not directly translate to full-die area. Fig.~\ref{fig:pareto} plots CIFAR-10 accuracy against simulated tile-level efficiency across tile heights for both raw and calibrated readout.

\section{Comparisons with the State of the Art}
\label{sec:sota}
\subsection{Silicon Compute-in-Memory Macros}
Table~\ref{tab:sota} compares our simulated tile metrics against published silicon CIM macros. Two caveats apply when interpreting efficiency across studies. First, measurement boundaries vary widely: \emph{array-level} numbers count only core MAC operations inside the macro, whereas \emph{full-network} numbers include buffers, interconnect, and data movement. For instance, Huang \emph{et al.} report both on the same chip: 918\,TOPS/W (array) versus 41.1\,TOPS/W (full network) at 1.8\,V—a $22\times$ gap—and 1880 versus 117\,TOPS/W at 1.3\,V~\cite{facim}. Second, the listed macros span process nodes from 0.18\,\textmu m down to 22\,nm, alongside varying precisions and sparsity assumptions; we therefore report native figures without technology normalization and explicitly note that our entry is simulated whereas all others are measured silicon.

\begin{table}[!t]
    \centering
    \caption{Compute-in-memory macros. All entries except this work are measured silicon.}
    \label{tab:sota}
    \resizebox{\columnwidth}{!}{%
    \begin{tabular}{|l|l|l|r|l|}
        \hline
        \textbf{Work} & \textbf{Node} & \textbf{Precision} & \textbf{TOPS/W} & \textbf{Level} \\
        \hline
        \multicolumn{5}{|l|}{\emph{ReRAM}} \\ \hline
        Liu, ISSCC'20~\cite{swtt}                 & 130\,nm & 3\,b W, 1\,b act & 78.4 & array \\ \hline
        Hung, JSSC'23~\cite{hung2023}             & 22\,nm  & 8-bit (8\,b/8\,b/19\,b) & 21.6 & array \\
        \hline
        \multicolumn{5}{|l|}{\emph{SRAM}} \\ \hline
        Huang, JETCAS'26~\cite{facim}             & 0.18\,\textmu m & INT8, 1.8\,V & 918  & array \\ \hline
        Huang, JETCAS'26~\cite{facim}             & 0.18\,\textmu m & INT8, 1.8\,V & 41.1 & network \\ \hline
        Challagundla, JETCAS'26~\cite{tdccim}     & 28\,nm & INT8 & 38.46 & network \\ \hline
        Lu, TVLSI'26~\cite{chargeshare}           & 28\,nm & multibit & 30.74 & array \\ \hline
        Zou, TCAS-II'26~\cite{sramlut}            & 28\,nm & INT8, normal & 2.32 & array \\ \hline
        Zou, TCAS-II'26~\cite{sramlut}            & 28\,nm & INT8, peak sparse & 72.93 & array \\ \hline
        Zou, TCAS-II'26~\cite{sramlut}            & 28\,nm & FP8, normal & 1.87$^{\mathrm{a}}$ & array \\ \hline
        Zou, TCAS-II'26~\cite{sramlut}            & 28\,nm & FP8, peak sparse & 31.42$^{\mathrm{a}}$ & array \\ \hline
        Zhang, ISCAS'26~\cite{infp}               & 45\,nm & BF16 & 17.97$^{\mathrm{a}}$ & array \\
        \hline
        \textbf{This work (sim.)} & 65\,nm & \textbf{FP2 W, 4\,b act} & \textbf{108.1} & \textbf{tile} \\
        \hline
        \multicolumn{5}{|l|}{\footnotesize $^{\mathrm{a}}$\,TFLOPS/W.} \\ \hline
    \end{tabular}%
    }
\end{table}

Our readout adopts the sign-weighted 2T2R (SW-2T2R) array of Liu \emph{et al.}~\cite{swtt}, in which both cells of a weight share one column and are driven with opposite voltage polarity so that the column current forms the signed sum. They report that local cancellation of positive and negative cell currents reduces IR drop, and that the SW-2T2R configuration draws $1.9\times$ less power than a 1T1R configuration of the same chip. Because both cells still load the column node, the loading gain of Eq.~(\ref{eq:loading_gain}) persists; our contribution is its compile-time correction, which is exact within the lumped model (Sec.~\ref{sec:calibration}). Their silicon prototype evaluates a 784--100--10 MLP on MNIST at 130\,nm, whereas we simulate 19 analog convolutional layers of ResNet-18 on CIFAR-10 (keeping the stem and classifier digital). Among the SRAM entries, the normal and peak-sparse results of~\cite{sramlut} reflect differences in both structural sparsity and supply voltage (0.9\,V versus 0.56\,V for INT8). Roy \emph{et al.}~\cite{shanbhag} established the analytical compute-SNR framework discussed in Sec.~\ref{sec:rsense}; our work builds on that framework by providing and validating a compile-time calibration for passive sense-resistor loading.

\subsection{Alternatives to Digital Calibration}
\subsubsection{Transimpedance Sensing}
A transimpedance amplifier (TIA) clamps the bitline to virtual ground ($v_{\text{bl}}=0$), preventing the loading factor $1+R_sG_{\text{col}}$ from arising altogether. However, this analog solution carries steep area and power penalties (Table~\ref{tab:tia}). An always-on TIA per bitline draws 192\,\textmu W per tile—roughly $100\times$ the 1.8\,\textmu W dissipated by the ReRAM array at $M=128$—totaling 1.05\,W across the network. At the accelerator's 425\,\textmu s per-image latency, continuous TIA bias consumes 446\,\textmu J per image, or $44\times$ the 10.2\,\textmu J compute energy. Duty-cycling each TIA so that it powers on only during tile readout (assuming a 5\,ns wake-up) lowers its energy to 0.92\,\textmu J per image. Even then, it exceeds the 0.67\,\textmu J consumed by our 4-bit digital correction multiply while still inflating tile area by 60\%. (With 8-bit factor codes, the multiply would cost 1.35\,\textmu J and lose the energy advantage to a duty-cycled TIA; 4-bit encoding tips the balance in favour of digital calibration.)

\begin{table}[!t]
    \centering
    \caption{Overhead of replacing passive sensing with per-bitline transimpedance amplifiers at $M{=}128$, $K{=}16$, one converter per column. Assumed per TIA: 12\,\textmu W, 1000\,\textmu m$^2$, 5\,ns wake-up.}
    \label{tab:tia}
    \resizebox{\columnwidth}{!}{%
    \begin{tabular}{|l|r|r|}
        \hline
         & \textbf{Passive $+$ calib.} & \textbf{TIA sensing} \\
        \hline
        Extra analog blocks   & none & 16 op-amps/tile \\ \hline
        Tile area             & 26\,457\,\textmu m$^2$ & 42\,457\,\textmu m$^2$ (\textbf{+60\%}) \\ \hline
        Network area (5464 tiles) & 144.6\,mm$^2$ & 232.0\,mm$^2$ \\ \hline
        Static power per tile & 0 & 192\,\textmu W ($\approx100\times$ array) \\ \hline
        Static energy per image & 0 & 446\,\textmu J ($44\times$ compute) \\ \hline
        Duty-cycled TIA, per image & 0 & 0.92\,\textmu J \\ \hline
        Correction multiply, per image & 0.67\,\textmu J & 0 \\
        \hline
    \end{tabular}%
    }
\end{table}

\subsubsection{BatchNorm Recalibration}
Adaptive BatchNorm statistics~\cite{joshi2020} recompute running BatchNorm parameters on the degraded hardware so that per-channel affine terms absorb the average current loss; while this avoids retraining, it still requires passing training data through the chip. Although this restores $B=256$ accuracy from chance level to 88.31\%, it does not eliminate the underlying attenuation (Table~\ref{tab:bn}).

\begin{table}[!t]
    \centering
    \caption{BatchNorm recalibration versus per-bitline calibration (sign-weighted readout, full 10,000-image test set, 4-bit activations, 6-bit ADC, 4-bit factor codes). Gaps are relative to the digital ceiling.}
    \label{tab:bn}
    \resizebox{\columnwidth}{!}{%
    \begin{tabular}{|c|r|r|r|r|r|r|}
        \hline
        $B{=}M$ & \textbf{Ceiling} & \textbf{Raw} & \textbf{BN-recal} & \textbf{Ours} & \textbf{BN gap} & \textbf{Our gap} \\
        \hline
        32  & 92.10 & 81.62 & 89.98 & \textbf{92.07} & $-2.12$ & $-0.03$ \\ \hline
        64  & 92.36 & 60.78 & 89.37 & \textbf{92.24} & $-2.99$ & $-0.12$ \\ \hline
        128 & 92.40 & 14.05 & 88.77 & \textbf{92.36} & $-3.63$ & $-0.04$ \\ \hline
        256 & 92.12 & 10.02 & 88.31 & \textbf{91.90} & $-3.81$ & $-0.22$ \\
        \hline
    \end{tabular}%
    }
\end{table}

Across tile heights, BatchNorm recalibration achieves 88.31--89.98\%, leaving a deficit relative to the digital ceiling that widens from 2.12 percentage points at $M=32$ to 3.81 points at $M=256$, whereas per-bitline calibration stays within 0.22 points everywhere. BatchNorm applies a single scale and offset per output channel after partial sums from multiple tiles have already merged, whereas ohmic loading varies across tiles within a channel (though we have not isolated the exact mechanism causing the gap to widen with $M$). Beyond accuracy, per-bitline calibration is closed-form rather than fitted, requires no calibration dataset, and extends directly to architectures lacking BatchNorm layers, such as transformer projections. Under distributed wire resistance, the same advantage holds: BatchNorm recalibration reaches 88.23--90.20\%, compared to 91.82--92.37\% for mesh-fitted per-bitline calibration (Table~\ref{tab:wire_net}).

\subsubsection{Hardware-Aware Training}
Hardware-aware training injects expected device and circuit non-idealities as noise during the forward pass so that the resulting weights learn to tolerate them~\cite{joshi2020}, but it requires retraining for each hardware model. Our calibration is computed directly from target conductances without retraining: blind compile-time calibration holds accuracy loss within 1.28 percentage points even at $\sigma_{dev}=20\%$ programming scatter (Sec.~\ref{sec:robustness}), while conductance drift is handled via elapsed-time or read-back updates (Sec.~\ref{sec:drift}).

\subsubsection{Write-Verify Programming}
\label{sec:writeverify}
Iterative write-verify programming reads each cell after a programming pulse and repeats until its conductance falls within tolerance of the target. While this tightens programming accuracy, it cannot eliminate ohmic loading: loading is a circuit-level effect that persists even when every cell hits its exact target conductance. Compensating for it during programming would require scaling every cell conductance in a column up by $(1+R_sG_{\text{col},j})$, which is physically infeasible with three-level cells whose LRS conductance cannot exceed its upper limit.

Furthermore, computing per-chip factors from post-programming read-back (\emph{Measured-$\alpha$} in Table~\ref{tab:variability}) yields no meaningful gain over compile-time factors, differing by at most 0.09 percentage points up to $\sigma_{dev}=20\%$. Because $\alpha_j$ depends on the aggregate column conductance $G_{\text{col},j}$ rather than individual cells, independent per-cell variations average down as $1/\sqrt{N}$ across the $N\le M$ conducting cells in the column, while the remaining log-normal mean shift ($\sigma_{dev}^2/2$, or 2\% at $\sigma_{dev}=20\%$) is uniform across all columns. Compile-time column sums therefore closely track programmed column sums without per-chip characterization.

The accuracy drop observed at large $\sigma_{dev}$ arises from individual cell weight errors rather than loading-gain mismatch—exact per-chip factors suffer the same loss. Mitigating that error requires tighter programming tolerances via write-verify: programming cells to $\sigma_{dev}\le5\%$ keeps blind compile-time calibration within 0.11 percentage points of the variability-free baseline (Table~\ref{tab:variability}). Thus, the two techniques are complementary: write-verify bounds cell-level scatter, while compile-time calibration removes circuit loading.

\section{Limitations}
\label{sec:limitations}
All findings in this study are simulation-based without silicon measurements. While our nodal solver is verified against \texttt{ngspice}, the circuit model itself has not been validated against fabricated hardware. It captures the shared sense resistor, distributed wordline and bitline wire resistance at both tile and network levels (Sec.~\ref{sec:wire}), and access-transistor on-resistance as a series element, but omits read noise, ReRAM $I$--$V$ nonlinearity, ADC offset and nonlinearity, and mismatch between $+V$ and $-V$ wordline drivers. Our $54\,\text{k}\Omega$ operating point scales a calibrated compact model by $100\times$ at fixed contrast; its LRS lies within the conductance range programmed on fabricated chips~\cite{wan2022}, though a single device combining this LRS with a contrast of 403 remains to be demonstrated. In addition, the TIA comparison relies on assumed per-amplifier power and area. Similarly, device and peripheral parameters are compiled from separate compact models and published macros across different nodes (Table~\ref{tab:params}), whereas a fabricated array would co-determine them. Energy and area figures represent tile-level estimates—conservatively costing bipolar drive as two DACs per row and including the 4-bit calibration multiply—without chip-level buffers, global interconnect, or control overheads. Our drift analysis relies on a power law fitted to phase-change memory due to the lack of comparable ReRAM exponents, and omits thermal dependence, which directly affects the time-law update. Finally, while headline accuracies average three trained networks per block size, all ablation sweeps evaluate a single checkpoint per $B$.

\section{Conclusion}
Under passive sense-resistor readout, tall ReRAM columns suffer deterministic ohmic attenuation of $1/(1+R_sG_{\text{col}})$, collapsing uncalibrated CIFAR-10 ResNet-18 accuracy at $M=128$ to 24.2\% on average across three trained networks. Because this attenuation depends solely on static programmed weights, a single compile-time 4-bit code per bitline cancels it without calibration data or retraining. Combining sign-weighted single-ADC readout, QAT at $B=M$, 4-bit activations, and 6-bit ADCs allows a 128-row tile to achieve $91.96\pm0.19\%$ accuracy—within 0.25 percentage points of its digital ceiling—at a simulated tile-level efficiency of 108.1\,TOPS/W, $2.8\times$ that of a calibrated 32-row tile. Distributed wire resistance constrains both cell resistance and tile height; with $54\,\text{k}\Omega$ cells, fitting the per-bitline constant to the compile-time resistive mesh stays within 0.14 percentage points of the lumped model up to $M=256$. While conductance drift invalidates static calibration within minutes, updating the stored constants from elapsed time without array read-back preserves accuracy within 0.75 points of the ceiling over one year, given known drift exponents. Validating these results in silicon is the natural next step. The simulator, hardware model, and experiment logs are available at~\cite{fp2_rram_cnn}.

\section*{Acknowledgment}
In accordance with the IEEE policy on the disclosure of artificial intelligence (AI) generated content, the authors report the following. Claude (Anthropic) was used as a coding assistant in developing the scripts; all AI-assisted code was read, executed, and validated by the authors. All remaining text in this paper was written by the authors, who take full responsibility for the content, the correctness of the reported results, and the conclusions drawn.

\balance
\bibliographystyle{IEEEtran}
\bibliography{references}

\end{document}